\documentclass[11pt,a4paper]{article}
\makeatletter
\renewcommand\paragraph{\@startsection{paragraph}{4}{\z@}%
  {1ex \@plus .5ex \@minus .2ex}{-1em}{\normalfont\normalsize\bfseries}}
\makeatother

\usepackage[margin=2.55cm]{geometry}
\usepackage{amsthm}
\renewenvironment{proof}[1][\proofname]{\par\smallskip\noindent\textit{#1.}\ }{\par\smallskip}

\newif\ifabstractheading
\renewenvironment{abstract}{\par\medskip\begingroup\leftskip=1cm\rightskip=1cm\parindent=0pt\global\abstractheadingtrue\everypar{\ifabstractheading\global\abstractheadingfalse\textbf{Abstract.}\ \fi}}{\par\endgroup}
\newcommand{\keywords}[1]{\par\medskip\noindent{\def\and{\unskip\ $\cdot$\ }\textbf{Keywords:}\ #1}}
\date{}

\usepackage[T1]{fontenc}
\usepackage{amsmath,amssymb}
\usepackage{newtxtext}
\usepackage[varvw]{newtxmath}
\usepackage{graphicx}
\usepackage[hidelinks]{hyperref}
\usepackage[backend=biber,style=alphabetic,maxalphanames=99,maxbibnames=99]{biblatex}
\DeclareLabelalphaTemplate{
  \labelelement{
    \field[final]{shorthand}
    \field{label}
    \field[strwidth=1,strside=left]{labelname}
  }
  \labelelement{
    \field{year}
  }
}
\usepackage{enumerate}

\newcommand{\norm}[1]{\lVert #1 \rVert}

\theoremstyle{plain}
\newtheorem{theorem}{Theorem}[section]
\newtheorem{lemma}[theorem]{Lemma}
\newtheorem{proposition}[theorem]{Proposition}
\theoremstyle{definition}
\newtheorem{definition}[theorem]{Definition}
\newtheorem{assumption}[theorem]{Assumption}

\newcommand{\grad}{g}
\newcommand{\loss}{\mathcal{L}}
\newcommand{\model}{w}

\newcommand{\nworkers}{n}
\newcommand{\nbyz}{f}
\newcommand{\honest}{\mathcal{H}}
\newcommand{\dimension}{d}
\newcommand{\workerindices}{[\nworkers]}
\newcommand{\refset}{\mathcal{S}}
\newcommand{\refcomplement}{\mathcal{S}^c}
\newcommand{\nreference}{\nworkers-\nbyz}
\newcommand{\subsets}[2]{\mathcal{P}^{#1}_{#2}}
\newcommand{\refsubsets}{\subsets{\nworkers}{\nreference}}
\newcommand{\refsubsetsdef}{\refsubsets \triangleq
  \{\refset \subset \workerindices : |\refset| = \nreference\}}
\newcommand{\vectorspace}{\mathbb{R}^{\dimension}}
\newcommand{\signspace}{\{-1,+1\}^{\dimension}}
\newcommand{\inputvectors}{\mathcal{X}}
\newcommand{\aggregator}{\mathrm{MV}}

\newcommand{\refmean}{\bar{x}_{\refset}}
\newcommand{\refcoordmean}[1]{\bar{x}_{\refset,#1}}
\newcommand{\refvariance}{V_{\refset}}
\newcommand{\refmeandef}{\refmean \triangleq
  \frac{1}{|\refset|}\sum_{i\in\refset}x_i}
\newcommand{\refvariancedef}{\refvariance \triangleq
  \frac{1}{|\refset|}\sum_{i\in\refset}\norm{x_i-\refmean}^{2}}
\newcommand{\kappasymbol}{\kappa^\star}
\newcommand{\kappastar}[1]{\kappasymbol(#1)}
\newcommand{\robustnessratio}[1]{%
  \frac{\norm{#1(x_1,\dots,x_{\nworkers})-\refmean}^{2}}{\refvariance}}
\newcommand{\kappastardef}[2][\vectorspace]{%
  \kappastar{#2} \triangleq
  \sup_{\substack{x_1,\dots,x_{\nworkers}\in #1 \\
    \refset\in\refsubsets \\ \refvariance>0}}\robustnessratio{#2}}

\begin{document}

\title{\textbf{Robust Binary-Compressed Communication in Distributed Learning and the Optimality of SignSGD}}
\author{Hallison Paz \qquad Arthur Danjou \qquad El Mahdi El Mhamdi\\[1ex]
  \normalsize CMAP, École Polytechnique, Institut Polytechnique de Paris\\
  \normalsize\texttt{\{hallison.paz, arthur.danjou, el-mahdi.el-mhamdi\}@polytechnique.edu}}
\maketitle

\begin{abstract}

Large-scale machine learning (ML) models are often trained in a distributed fashion, bringing in classic distributed computing problems such as network bandwidth and fault tolerance.
In the last decade, distributed machine learning has emerged as an important field at the intersection of AI and distributed computing, in which bridging compression and robustness remains underexplored.
Binary compression is the extreme case where each worker sends 1 bit per coordinate. In ML, SignSGD implements this strategy: each worker sends the signs of its gradient, and the server returns a coordinate-wise aggregate of these signs, usually their majority vote. It is well known that SignSGD offers some form of \emph{fault tolerance}, but the extent to which SignSGD is \emph{Byzantine} fault tolerant has been so far an open question, only partially answered through additional assumptions.
In this work, we prove that majority vote over sign vectors is
(i)~a robust aggregation rule against omniscient, colluding adversaries controlling $\nbyz$ of the $\nworkers$ workers for every $\nbyz < \nworkers/2$ with no assumption on the inputs, and {}
(ii)~an \emph{optimal} aggregator when gradient inputs and outputs are binary vectors.
As a consequence, we show that (iii)~SignSGD with majority vote is Byzantine fault tolerant.
Our analysis leverages a recently introduced metric for robustness, the \textit{robustness coefficient} $\kappa^\star(\cdot)$ of \cite{bareilles2026optimal} (PODC 2026).

Specifically, with deterministic tie-breaking, the robustness coefficient of majority vote is
$\kappastar{\aggregator} = \frac{\nworkers-1}{\nworkers-2\nbyz+1}$ for odd $\nworkers$
and $\frac{\nworkers}{\nworkers-2\nbyz}$ for even $\nworkers$.
For odd $\nworkers$, it equals the universal lower bound $\frac{\nbyz}{\nworkers-2\nbyz}$ of~\cite{bareilles2026optimal} at the largest admissible value $\nbyz = \frac{\nworkers-1}{2}$.
No deterministic rule with binary inputs and outputs has a smaller coefficient.
These closed forms show that an odd number of workers is preferable, and that the cost of one-bit aggregation, relative to the universal lower bound, is largest when there are few adversaries. {}
Finally, majority vote can be wrong in a coordinate only if at least a fraction $1/(\kappastar{\aggregator}+1)$ of the honest workers is wrong there.
Under the same assumptions as the original SignSGD work of~\cite{bernstein2018signsgd} (homogeneous data, growing batch size), our result yields convergence with no assumption on the shape of the gradient noise.

\keywords{Distributed learning  \and Byzantine fault tolerance \and Robust aggregation \and Gradient compression.}
\end{abstract}

\newpage

\section{Introduction}

Training modern machine learning models is often distributed across many workers that compute gradients on local data and send them to a central server, which aggregates them and broadcasts an update~\cite{li2014communication}.
This architecture inherits the classical concerns of \textit{distributed computing}. In particular, communication may be a bottleneck, and some workers may fail to follow the protocol.

We adopt the \textit{Byzantine faults model}~\cite{lamport1982byzantine}, in which up to $\nbyz$ of the $\nworkers$ workers may send arbitrary messages, possibly with full knowledge of the other workers' messages and in collusion with one another.
We call such workers \emph{adversarial}, and we make no assumption on why they deviate.
Malfunctions and deliberate attacks are both modelled as adversarial behaviour. Since the server cannot tell honest messages from adversarial ones, robustness rests on the \emph{aggregation rule}.
Rules such as Krum and MultiKrum~\cite{blanchard2017machine}, the coordinate-wise median and trimmed mean~\cite{yin2018byzantine}, or Bulyan~\cite{elmhamdi2018hidden} replace the plain average with an estimator that limits the influence of any $\nbyz$ inputs~\cite{el2020robust, rouault2022practical, gaucher2026, bouhata2025byzantine}.

A standard way to quantify this robustness is to bound how far the aggregate can lie from the mean of the honest inputs, relative to the spread of those inputs~\cite{allouah2023fixing}. {}
This notion was recently made exact through the \emph{robustness coefficient} $\kappastar{F}$ of a rule $F$, defined as the smallest constant for which such a bound holds~\cite{bareilles2026optimal}. {}
Because the server does not know which workers are honest, the bound must hold for every candidate honest set of size $\nworkers-\nbyz$.
The same work shows that every aggregation rule $F$ over $\vectorspace$ satisfies $\kappastar{F} \geq \nbyz/(\nworkers-2\nbyz)$.

Robust aggregation is usually studied for real-valued messages. However, communication efficiency calls for compressing them.
SignSGD with majority vote~\cite{bernstein2018signsgd} is an extreme case where
each worker sends only the sign of each gradient coordinate, and the server returns the coordinate-wise majority.
Communication then drops to 1 bit per coordinate in both directions, against 32 bits for full-precision.
Majority vote is also a natural fault-tolerance mechanism, since no single worker can heavily influence the outcome.
Its robustness has so far been analysed through convergence rates that depend on distributional assumptions on the honest gradients~\cite{bernstein2019signsgd, akoun2022signsgdfaulttoleranceblindbyzantine, jin2024sign, mengoli2025signsgd}.

We investigate the following open question: \emph{how much robustness does the aggregation rule retain when every message is reduced to a single bit?}
We answer this question by computing the robustness coefficient of majority vote over sign vectors, with no assumption on the inputs.
With ties broken deterministically, we obtain
\[
    \kappastar{\aggregator} = \frac{\lfloor \nworkers/2 \rfloor}{\lceil \nworkers/2 \rceil - \nbyz}
\]
The even case coincides with the odd case for $\nworkers+1$ workers, $\nbyz+1$ of them adversarial.
Since a tie always resolves to the same output, the tie-breaking rule behaves as one additional adversarial vote. {}
Even without adversarial workers, the coefficient is greater than zero.
This is the cost of rounding the honest mean to a sign vector.
For even $\nworkers$, the coefficient equals $\nworkers/(\nworkers-2\nbyz)$, while the universal lower bound equals $\nbyz/(\nworkers-2\nbyz)$.
The two differ only in their numerators, and both depend only on the fraction $\nbyz/\nworkers$ of adversarial workers. {} {}
For odd $\nworkers$, at the largest admissible value $\nbyz = (\nworkers-1)/2$, majority vote attains this lower bound exactly, so binary compression costs nothing there.
For even $\nworkers$, the extra vote induced by tie-breaking prevents this match.
Moreover, no deterministic rule with binary inputs and outputs has a smaller coefficient.
Majority vote is therefore minimax optimal among binary rules.
Finally, this coefficient also yields a convergence guarantee: through a short deterministic lemma, we show that SignSGD with majority vote converges for every $\nbyz < \nworkers/2$, against omniscient and colluding adversaries.

\subsection{Contributions}

\begin{enumerate}[(i)]
  \item \textbf{Exact robustness coefficient.}
    We compute $\kappastar{\aggregator}$ in closed form for coordinate-wise majority vote with sign inputs and deterministic tie-breaking (Theorem~\ref{thm:main}).
    The proof reduces the problem to a single coordinate. There, the worst case is set by the smallest number of workers of the candidate honest set that can support the output.
  \item \textbf{Minimax optimality.}
    No deterministic aggregation rule with binary inputs and outputs, coordinate-wise or not, achieves a smaller robustness coefficient than majority vote (Theorem~\ref{thm:binary_minimax}).
    \item \textbf{Byzantine fault tolerance of SignSGD.}
    Majority vote can be wrong in a coordinate only if at least a fraction $1/(\kappastar{\aggregator}+1)$ of the honest workers is wrong there, no matter what the adversarial workers send (Lemma~\ref{lem:sign_transfer}). {}
    This lemma links the robustness coefficient, which concerns the mean of the honest signs, to the sign of the true gradient.
    Combined with the analysis of~\cite{bernstein2018signsgd} and their assumptions, it shows that SignSGD with majority vote converges for every $\nbyz < \nworkers/2$, against omniscient and colluding adversaries (Theorem~\ref{thm:convergence}).
  \item \textbf{Hierarchy of bounds.}
    We relate the universal lower bound over $\vectorspace$ of~\cite{bareilles2026optimal}, the exact binary coefficient, and an upper bound for binary rules that respect agreement among $\nworkers-\nbyz$ workers (Proposition~\ref{prop:hierarchy}).
    For odd $\nworkers$, all three coincide at the largest admissible value $\nbyz = (\nworkers-1)/2$, which is the largest number of adversarial workers that any aggregation rule can tolerate~\cite{rousseeuw1985multivariate}.
    \item \textbf{Cost of tie-breaking.}
    For even $\nworkers$, tie-breaking acts as one extra adversarial worker (Section~\ref{sec:tie}).
    Every deterministic binary rule pays at least this price.
    Therefore, for a fixed $\nbyz$, $\nworkers-1$ workers (odd) give a smaller coefficient than $\nworkers$ workers (even).

\end{enumerate}

\paragraph{Organisation.}
Section~\ref{sec:model} sets up the model and the robustness coefficient.
Section~\ref{sec:main} states and proves the exact coefficient.
Section~\ref{sec:minimax} establishes minimax optimality and the hierarchy of bounds.
Section~\ref{sec:convergence} turns the coefficient into a convergence guarantee for SignSGD.
Section~\ref{sec:discussion} discusses the price of one-bit aggregation, the cost of tie-breaking, and open problems.

\subsection{Related work}

\paragraph{Robustness of SignSGD.}

Majority vote was first shown to converge when fewer than half of the workers are \emph{blind} adversaries, that is, adversaries that manipulate their own gradient without observing the others', under unimodal, symmetric gradient noise~\cite{bernstein2019signsgd}.
Subsequent works considered stronger adversaries.
In~\cite{jin2024sign}, adversarial workers are modelled through the probability that they send the opposite sign, under heterogeneous data.
In~\cite{akoun2022signsgdfaulttoleranceblindbyzantine, mengoli2025signsgd}, adversaries are omniscient and may collude, but assumptions are made on the attackers, namely, that they follow an optimal worst-case attack, to oppose the true gradient sign on every coordinate.
These analyses guarantee convergence when $\nbyz/\nworkers < 1 - 1/(2p)$, where $p$ is the probability that an honest worker sends the correct sign. In our work, we stick to the \emph{orthodox} approach of distributed computing, consisting in making \emph{no assumption} on what policy is followed by the adversaries.

The aforementioned guarantees depend on the distribution of honest gradients through $p$ or the signal-to-noise ratio.
Our result is a property of the aggregation rule alone, valid for arbitrary inputs, and it is exact rather than an upper bound.
Since robustness coefficients enter convergence analyses linearly~\cite{allouah2023fixing}, the two approaches are complementary. Section~\ref{sec:convergence} shows that this remains true for sign aggregation: there, the batch size controls $p$, and no condition relates $\nbyz/\nworkers$ to $p$.

\paragraph{Robustness coefficients.}
The notion of $(\nbyz,\kappa)$-robustness~\cite{allouah2023fixing} and its sharpening into the robustness coefficient~\cite{bareilles2026optimal} have been applied to real-valued rules such as the geometric median, the coordinate-wise median and trimmed mean, Krum, and MultiKrum.
The resulting analyses are tight only up to numerical constants~\cite{allouah2023fixing}, and some of them were later shown to be loose~\cite{bareilles2026optimal}.
To our knowledge, majority vote over sign vectors is the first aggregation rule whose robustness coefficient is known exactly, constants included.
\section{Model and Definitions}
\label{sec:model}

\subsection{Setting and Notation}

We consider $\nworkers$ workers, indexed by $[\nworkers] \triangleq \{1, \dots, \nworkers\}$, and a central server, in the setting of SignSGD with majority vote~\cite{bernstein2018signsgd}.
At each round, every worker $i$ sends a sign vector $x_i \in \signspace$ to the server.
An honest worker sends the coordinate-wise sign of its local gradient, while up to $\nbyz < \nworkers/2$ adversarial workers may send arbitrary sign vectors, possibly in collusion.
The server aggregates the received tuple $\inputvectors = (x_1, \dots, x_\nworkers)$ by coordinate-wise majority vote:
\begin{equation}
[\aggregator(x_1, \dots, x_\nworkers)]_j = \operatorname{sign}\left( \sum_{i=1}^\nworkers x_{i, j} \right), \quad \forall j \in \{1, \dots, \dimension\},
\label{eq:majority}
\end{equation}
where $\operatorname{sign}(t) = 1$ for $t > 0$, $\operatorname{sign}(t) = -1$ for $t < 0$, and ties are broken deterministically via $\operatorname{sign}(0) = 1$.
More generally, we call \emph{binary aggregation rule} (or simply \emph{aggregator}) any map $F \colon (\signspace)^\nworkers \to \signspace$. In particular, majority vote is an instance of a binary aggregation rule.

Let $\refsubsetsdef$ denote the family of all subsets of $[\nworkers]$ of cardinality $\nworkers-\nbyz$, let $\refset \in \refsubsets$ be an arbitrary subset of worker indices, and let $\refcomplement = [\nworkers] \setminus \refset$ denote its complement, so that $|\refcomplement| = \nbyz$ and $|\refset| = \nworkers - \nbyz$. {}
The set $\refset$ plays the role of a candidate honest set.
Since the server cannot identify the honest workers, robustness guarantees must hold for every $\refset \in \refsubsets$.
The empirical mean and variance of the
honest workers (input vectors indexed by $\refset$) are defined respectively by
\begin{equation}
\refmeandef, \qquad \refvariancedef.
\end{equation}

\subsection{Robustness Coefficient}

\paragraph{General definition.}
The \emph{robustness coefficient} of an aggregation rule $F \colon (\vectorspace)^\nworkers \to \vectorspace$, following~\cite{bareilles2026optimal}, is
\begin{equation}
  \kappastar{F} \triangleq
  \sup_{\substack{x_1, \dots, x_\nworkers \in \vectorspace \\ \refset \in \refsubsets}}
  \frac{\|F(x_1, \dots, x_\nworkers) - \refmean\|^2}{\refvariance},
  \label{eq:kappa_general}
\end{equation}
with the convention $0/0 = -\infty$, and $c/0 = +\infty$ for $c > 0$. {}
The supremum ranges jointly over all input vectors and all $\refset \in \refsubsets$. {}
Equivalently, for all inputs and all $\refset \in \refsubsets$, $\kappastar{F}$ is the smallest constant $\kappa$ such that $\|F(x_1, \dots, x_\nworkers) - \refmean\|^2 \leq \kappa\, \refvariance$.
This recovers the $(\nbyz, \kappa)$-robustness of~\cite{allouah2023fixing}, which holds exactly when $\kappa \geq \kappastar{F}$.
Every aggregation rule over $\vectorspace$ satisfies the \textit{universal lower bound} $\kappastar{F} \geq \nbyz/(\nworkers - 2\nbyz)$~\cite{bareilles2026optimal}.

\paragraph{Restriction to sign vectors.}

Definition~\eqref{eq:kappa_general} lets each worker send any real vector.
For majority vote, however, the server only ever receives sign vectors.
For the rule $(x_1, \dots, x_\nworkers) \mapsto \operatorname{sign}\bigl(\sum_i \operatorname{sign}(x_i)\bigr)$, rescaling all inputs by $\lambda \to 0$ drives $\refvariance$ to $0$, while the output keeps norm $\sqrt{\dimension}$.
We therefore evaluate the same expression on the domain of binary aggregation rules: for $F \colon (\signspace)^\nworkers \to \signspace$,
\begin{equation}
\kappastardef[\signspace]{F}.
\label{eq:kappa}
\end{equation}

Throughout the paper, the robustness coefficient of a binary aggregation rule, and in particular $\kappastar{\aggregator}$, refers to~\eqref{eq:kappa}.
Since the supremum is now taken over a smaller set, the coefficient on sign vectors may be smaller than over $\vectorspace$.
In particular, the universal lower bound $\nbyz/(\nworkers - 2\nbyz)$ does not transfer automatically.
Section~\ref{sec:minimax} shows that it still holds for binary aggregation rules.
Note that $\refvariance$ is zero if and only if all vectors indexed by $\refset$ coincide. Equation~\eqref{eq:kappa} excludes these inputs.
For majority vote, this changes nothing, since the output then equals the common vector of $\refset$ (Section~\ref{sec:main}).
\section{Exact Robustness Coefficient of Majority Vote}
\label{sec:main}

\begin{theorem}[Robustness Coefficient of Majority Vote]
\label{thm:main}

Let $\nworkers \geq 2$ and $\nbyz \in \mathbb{N}$ satisfy $\nbyz < \nworkers/2$.
The robustness coefficient~\eqref{eq:kappa} of the coordinate-wise majority vote aggregator $\aggregator$ with deterministic tie-breaking $\operatorname{sign}(0) = 1$ is:
\begin{equation}
\kappastar{\aggregator} = \begin{cases}
\dfrac{\nworkers - 1}{\nworkers - 2\nbyz + 1} & \text{if } \nworkers \text{ is odd}, \\[10pt]
\dfrac{\nworkers}{\nworkers - 2\nbyz} & \text{if } \nworkers \text{ is even}.
\end{cases}
\label{eq:main}
\end{equation}

Equivalently, $\kappastar{\aggregator} = \lfloor \nworkers/2 \rfloor / (\lceil \nworkers/2 \rceil - \nbyz)$ for every $\nworkers$.
In particular, at the largest admissible value of $\nbyz$, $\kappastar{\aggregator} = \nbyz$ for odd $\nworkers$ (where $\nbyz = \frac{\nworkers-1}{2}$), and $\kappastar{\aggregator} = \nbyz + 1$ for even $\nworkers$ (where $\nbyz = \frac{\nworkers}{2} - 1$).
\end{theorem}

\begin{figure}[h]
  \centering
  \includegraphics[width=0.75\textwidth]{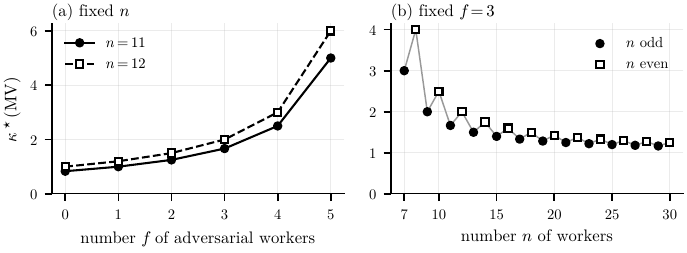}
  \caption{Robustness coefficient of majority vote.
  (a)~$\kappastar{\aggregator}$ grows with $\nbyz$, and the even case $\nworkers=12$ lies above the odd case $\nworkers=11$.
  (b)~For a fixed $\nbyz=3$, every even $\nworkers$ has a larger coefficient than $\nworkers-1$.
  }
  \label{fig:parity}
\end{figure}

\paragraph{Interpretation.}
Three features of~\eqref{eq:main} deserve comment.
First, the coefficient does not depend on the dimension $\dimension$.
The worst case is already attained in dimension $\dimension=1$: the constructions of Lemma~\ref{lem:lift} replicate a scalar configuration across coordinates, and the upper bound is a weighted average of coordinate ratios.
Second, it is positive even when $\nbyz = 0$, where it equals $(\nworkers-1)/(\nworkers+1)$ for odd $\nworkers$ and $1$ for even $\nworkers$.
This is the cost of rounding: the output of majority vote is a sign vector, while the mean of $\refset$ can lie anywhere in $[-1,1]^\dimension$.
Third, the coefficient increases with $\nbyz$.
For odd $\nworkers$, it reaches $\nbyz$ at the largest admissible value $\nbyz = (\nworkers-1)/2$, where it coincides with the universal lower bound $\nbyz/(\nworkers-2\nbyz)$ of~\cite{bareilles2026optimal}. {}
Figure~\ref{fig:parity} shows both parities.
For a fixed $\nbyz$, an even number of workers always gives a larger coefficient than one worker fewer.
Section~\ref{sec:tie} discusses why.

The rest of this section proves Theorem~\ref{thm:main}. We compute the statistics of a single coordinate,
express and bound the coordinate ratio,
and lift the bound to $\dimension$ coordinates.

\subsection{Coordinate-Wise Statistics}
\label{sec:coord_stats}

Because the majority vote operator $\aggregator$ and the Euclidean squared norm decouple coordinate by coordinate, we begin by analyzing an arbitrary single coordinate $j \in [\dimension]$.
Throughout the proof, we fix an input $(x_1, \dots, x_\nworkers) \in (\signspace)^\nworkers$ and write $\aggregator_j \triangleq [\aggregator(x_1, \dots, x_\nworkers)]_j$ for the output in coordinate $j$.

Fix an arbitrary subset $\refset \in \refsubsets$.
Let $k_j \triangleq \left| \{i \in \refset : x_{i, j} = +1\} \right| \in \{0, 1, \dots, \nworkers-\nbyz\}$ be the number of workers of
$\refset$ whose $j$-th coordinate is $+1$. Therefore, the remaining $\nworkers - \nbyz - k_j$ workers in $\refset$ send $x_{i, j} = -1$.
The empirical mean along coordinate $j$ is:
\begin{equation}
\refcoordmean{j} = \frac{1}{\nworkers-\nbyz} \left[ k_j (+1) + (\nworkers - \nbyz - k_j)(-1) \right] = \frac{2k_j - (\nworkers-\nbyz)}{\nworkers-\nbyz}.
\label{eq:mean_coord}
\end{equation}
The empirical variance along coordinate $j$ is $V_j \triangleq \frac{1}{|\refset|}\sum_{i\in\refset}(x_{i,j}-\refcoordmean{j})^2$, so that $\refvariance = \sum_{j=1}^{\dimension} V_j$. {}
Since $x_{i, j} \in \{-1, +1\}$, we have $x_{i, j}^2 = 1$ for all workers, and the identity $\operatorname{Var}(X) = \mathbb{E}[X^2] - (\mathbb{E}[X])^2$ gives
\begin{equation}
V_j = 1 - \refcoordmean{j}^2 = 1 - \left( \frac{2k_j - (\nworkers-\nbyz)}{\nworkers-\nbyz} \right)^2 = \frac{4k_j(\nworkers - \nbyz - k_j)}{(\nworkers-\nbyz)^2}.
\label{eq:var_coord}
\end{equation}

\subsection{Coordinate Ratio}
\label{sec:ratio}

\begin{lemma}
\label{lem:ratio}
Let $N_j \triangleq (\aggregator_j - \refcoordmean{j})^2$, and let $a_j$ denote the number of workers in $\refset$ whose $j$-th coordinate equals $\aggregator_j$.
If $V_j > 0$, i.e., $1 \le a_j \le \nworkers - \nbyz - 1$, then
\begin{equation}
\rho_j \triangleq \frac{N_j}{V_j} = \frac{\nworkers - \nbyz - a_j}{a_j}.
\label{eq:rho}
\end{equation}
\end{lemma}

In words, $\rho_j$ is the number of workers in $\refset$ opposed to the aggregate outcome, divided by the number of workers in $\refset$ agreeing with it.

\begin{proof} {}
\emph{Case $\aggregator_j = +1$.}
By~\eqref{eq:mean_coord}, $N_j = (1 - \refcoordmean{j})^2 = \frac{4(\nworkers - \nbyz - k_j)^2}{(\nworkers-\nbyz)^2}$, and dividing by~\eqref{eq:var_coord}:
\begin{equation}
\rho_j = \frac{\nworkers - \nbyz - k_j}{k_j}.
\label{eq:rho_plus}
\end{equation}
\emph{Case $\aggregator_j = -1$.}
Similarly, $N_j = (-1 - \refcoordmean{j})^2 = \frac{4k_j^2}{(\nworkers-\nbyz)^2}$, and
\begin{equation}
\rho_j = \frac{k_j}{\nworkers - \nbyz - k_j}.
\label{eq:rho_minus}
\end{equation}
In the first case $a_j = k_j$, and in the second $a_j = \nworkers - \nbyz - k_j$; in both, \eqref{eq:rho_plus} and~\eqref{eq:rho_minus} read $\rho_j = (\nworkers - \nbyz - a_j)/a_j$.
\end{proof}
\qed

\subsection{Bounding the Coordinate Ratio}
\label{sec:bound}

Let $\tau_j$ denote the minimum number of votes, among the $\nworkers$, that the output $\aggregator_j$ needs to win the vote in coordinate $j$. There are three cases:
\begin{equation}
\tau_j \triangleq
\begin{cases}
\frac{\nworkers+1}{2} & \text{if } \nworkers \text{ is odd},\\[4pt]
\frac{\nworkers}{2} & \text{if } \nworkers \text{ is even and } \aggregator_j = +1,\\[4pt]
\frac{\nworkers}{2} + 1 & \text{if } \nworkers \text{ is even and } \aggregator_j = -1.
\end{cases}
\label{eq:threshold}
\end{equation}
For odd $\nworkers$, no tie can occur, and a strict majority requires at least $\frac{\nworkers+1}{2}$ votes.
For even $\nworkers$, ties are possible, and the rule breaks them via $\operatorname{sign}(0) = 1$, introducing a directional asymmetry between positive and negative outcomes: $+1$ only requires at least half of the votes, while $-1$ requires a strict majority.

\begin{lemma}
\label{lem:coord}
For every input, every $\refset \in \refsubsets$ and every coordinate $j$ with $V_j > 0$,
\begin{equation}
a_j \geq \tau_j - \nbyz
\qquad\text{and}\qquad
\rho_j \le \frac{\nworkers - \tau_j}{\tau_j - \nbyz}.
\label{eq:coord_bound}
\end{equation}
Consequently, $\rho_j \le \frac{\nworkers-1}{\nworkers-2\nbyz+1}$ if $\nworkers$ is odd.
If $\nworkers$ is even, $\rho_j \le \frac{\nworkers}{\nworkers-2\nbyz}$ when $\aggregator_j = +1$, and $\rho_j \le \frac{\nworkers-2}{\nworkers-2\nbyz+2}$ when $\aggregator_j = -1$.
\end{lemma}

\begin{proof}
The workers in $\refset$ contribute $a_j$ votes for $\aggregator_j$, and the $\nbyz$ workers in its complement $\refcomplement$ can contribute at most $\nbyz$ additional votes.
Since $\aggregator_j$ wins the vote, it receives at least $\tau_j$ votes, so $a_j + \nbyz \geq \tau_j$.
By~\eqref{eq:rho}, $\rho_j = \frac{\nworkers - \nbyz}{a_j} - 1$ is a strictly decreasing function of $a_j$.
Therefore it has its largest value at the smallest admissible $a_j$, that is, $a_j = \tau_j - \nbyz$:
\begin{equation}
\rho_j \le \frac{\nworkers - \nbyz}{\tau_j - \nbyz} - 1 = \frac{\nworkers - \tau_j}{\tau_j - \nbyz}.
\end{equation}
Substituting~\eqref{eq:threshold} gives the three values stated in the lemma.
\qed
\end{proof}

For even $\nworkers$,
the bound for the output $+1$ is the larger one, since $n > n - 2$ and $n - 2f < n - 2f + 2$.
As a result, for every coordinate $j$ with $V_j > 0$, $\rho_j$ is at most the right-hand side of~\eqref{eq:main}.

\subsection{From One Coordinate to $\dimension$ Coordinates}
\label{sec:lift}

\begin{lemma}
\label{lem:lift}
For every input and every $\refset\in\refsubsets$ with $\refvariance>0$, let $J_+ \triangleq \{j : V_j > 0\}$.
Then $\norm{\aggregator(\inputvectors)-\refmean}^2/\refvariance \le \max_{j \in J_+}\rho_j$.
Conversely, for every $\refset$ there is an input on which every coordinate attains the bound of Lemma~\ref{lem:coord} (the larger one when $\nworkers$ is even), that is, the value $\frac{\nworkers-1}{\nworkers-2\nbyz+1}$ for odd $\nworkers$, and $\frac{\nworkers}{\nworkers-2\nbyz}$ for even $\nworkers$.
\end{lemma}

\begin{proof} {}
\emph{Coordinates with zero variance.}
If $V_j = 0$, all $\nworkers-\nbyz$ workers of $\refset$ cast the same vote in coordinate $j$.
Since $\nbyz < \nworkers/2$, this is a strict majority.
Hence, $\aggregator_j = \refcoordmean{j}$ and $N_j = 0$, so such coordinates contribute to neither the numerator nor the denominator.
The set $J_+$ is non-empty because $\refvariance = \sum_j V_j > 0$.

\emph{Upper bound.}
Since $\norm{\aggregator(\inputvectors) - \refmean}^2 = \sum_j N_j$ and $\refvariance = \sum_j V_j$, and coordinates outside $J_+$ contribute nothing,
\begin{equation}
\frac{\norm{\aggregator(\inputvectors) - \refmean}^2}{\refvariance}
= \frac{\sum_{j \in J_+} N_j}{\sum_{j \in J_+} V_j}
= \sum_{j \in J_+} \frac{V_j}{\sum_{k \in J_+} V_k}\, \rho_j
\le \max_{j \in J_+} \rho_j.
\label{eq:multidim_upper}
\end{equation}

\emph{Attainment.}
We fix any subset $\refset$ of size $\nworkers-\nbyz$ and construct an input on which every coordinate attains the bound.
By Lemma~\ref{lem:ratio}, the bound of Lemma~\ref{lem:coord} is attained in a coordinate when exactly $a_j = \tau_j - \nbyz$ workers of $\refset$ agree with the output.
This requires the $\nbyz$ workers of $\refcomplement$ to vote for the output.
Note that $1 \le a_j \le \nworkers-\nbyz-1$ in both cases below, so $V_j > 0$ and~\eqref{eq:rho} applies.
Let $\mathbf{1} = (1, 1, \dots, 1)^\top \in \vectorspace$.

\emph{Case A: $\nworkers$ is odd.}
Exactly $\frac{\nworkers-1}{2}$ workers in $\refset$ choose $x_i = \mathbf{1}$, the remaining $\frac{\nworkers+1}{2} - \nbyz$ workers in $\refset$ choose $x_i = -\mathbf{1}$, and all $\nbyz$ workers in $\refcomplement$ choose $x_i = -\mathbf{1}$.
The count of $-1$ votes is $\left(\frac{\nworkers+1}{2} - \nbyz\right) + \nbyz = \frac{\nworkers+1}{2}$.
This is a strict majority, so $\aggregator(x_1, \dots, x_\nworkers) = -\mathbf{1}$. {}
Then $a_j = \frac{\nworkers+1}{2} - \nbyz = \tau_j - \nbyz$ in every coordinate, and~\eqref{eq:rho} gives $\rho_j = \frac{\nworkers-1}{\nworkers-2\nbyz+1}$.

\emph{Case B: $\nworkers$ is even.}
Exactly $\frac{\nworkers}{2} - \nbyz$ workers in $\refset$ choose $x_i = \mathbf{1}$, the remaining $\frac{\nworkers}{2}$ workers in $\refset$ choose $x_i = -\mathbf{1}$, and all $\nbyz$ workers in $\refcomplement$ choose $x_i = \mathbf{1}$.
The count of $+1$ votes is $\left(\frac{\nworkers}{2} - \nbyz\right) + \nbyz = \frac{\nworkers}{2}$, producing an exact tie in every coordinate.
By the tie-breaking rule, $\aggregator(x_1, \dots, x_\nworkers) = \mathbf{1}$. {}
Then $a_j = \frac{\nworkers}{2} - \nbyz = \tau_j - \nbyz$ in every coordinate, and~\eqref{eq:rho} gives $\rho_j = \frac{\nworkers}{\nworkers-2\nbyz}$.

In both cases, every coordinate has the same $N_j$ and $V_j$, so the dimension $\dimension$ cancels out and the ratio in~\eqref{eq:kappa} equals the coordinate ratio. This proves that the bounds are tight.
\qed
\end{proof}

\paragraph{Proof of Theorem~\ref{thm:main}.}
Let $\bar\kappa$ denote the right-hand side of~\eqref{eq:main}.
Proving $\kappastar{\aggregator} = \bar\kappa$ amounts to two statements: no
configuration yields a ratio larger than $\bar\kappa$, and some configuration yields exactly $\bar\kappa$.

\emph{Step 1: upper bound.}
Take any input and any $\refset \in \refsubsets$ with $\refvariance > 0$.
For each coordinate $j$ with $V_j > 0$, Lemma~\ref{lem:ratio} expresses the coordinate ratio $\rho_j$ in terms of the number $a_j$ of agreeing workers, and Lemma~\ref{lem:coord} bounds it by $\bar\kappa$.
For even $\nworkers$, this uses that the bound for outputs $-1$ is smaller than the bound for outputs $+1$.
By Lemma~\ref{lem:lift}, the full ratio is a weighted average of these coordinate ratios, so
\begin{equation}
\frac{\norm{\aggregator(\inputvectors) - \refmean}^2}{\refvariance}
\;\le\; \max_{j \in J_+} \rho_j
\;\le\; \bar\kappa.
\end{equation}
Since this holds for every input and every $\refset$, taking the supremum gives $\kappastar{\aggregator} \le \bar\kappa$.

\emph{Step 2: lower bound.} Lemma~\ref{lem:lift} (Case~A for odd $\nworkers$, Case~B for even $\nworkers$) gives an input in which every coordinate has ratio exactly $\bar\kappa$.
For this input, the full ratio equals $\bar\kappa$, so $\kappastar{\aggregator} \geq \bar\kappa$.
\qed

\section{Optimality of Majority Vote}
\label{sec:minimax}

After computing $\kappastar{\aggregator}$ exactly, we now ask whether another aggregator with binary inputs and outputs can do better. The answer is no. Among binary rules, majority vote has the smallest value of $\kappastar{F}$ over $F\in\mathcal{F}_{\mathrm{bin}}$. We then compare this value with two other numbers.
Below it, there is the universal lower bound $\nbyz/(\nworkers-2\nbyz)$ of~\cite{bareilles2026optimal}, which holds for every aggregation rule, binary or not.
Above it, there is the upper bound $\nworkers-\nbyz-1$, which holds for every binary rule that respects agreement among workers, as defined below.
The three numbers become equal when $\nbyz$ takes its largest admissible value, $\nbyz = (\nworkers-1)/2$, for odd $\nworkers$.

Let $\mathcal{F}_{\mathrm{bin}}$ denote the class of deterministic binary aggregation rules,
coordinate-wise or not.
Randomized rules, such as majority vote with random tie-breaking, are outside the scope of this work.
\begin{definition}[Unanimity-preserving rule]
\label{def:unanimity}
A rule $F \in \mathcal{F}_{\mathrm{bin}}$ is \emph{unanimity-preserving} if it follows any $\nworkers - \nbyz$ workers that agree: for every input $\inputvectors$, every coordinate $j$ and every $\refset \in \refsubsets$, if $x_{i,j} = s$ for all $i \in \refset$, then $[F(\inputvectors)]_j = s$.
For example, majority vote is unanimity-preserving, since $\nworkers - \nbyz > \nworkers/2$.
\end{definition}

Recall that~\eqref{eq:kappa} excludes the inputs with $\refvariance = 0$.
For a unanimity-preserving rule, this exclusion changes nothing, since the output then equals the common vector of $\refset$.
For other binary rules, \eqref{eq:kappa} ignores these inputs, while~\eqref{eq:kappa_general} would give them the value $+\infty$ when the output differs from the common vector.

\subsection{Minimax Optimality of Majority Vote}

\begin{theorem}
\label{thm:binary_minimax}

Let $\nworkers \geq 2$ and $\nbyz < \nworkers/2$. For every aggregation rule $F \in \mathcal{F}_{\mathrm{bin}}$, where $\kappastar{F}$ denotes the binary robustness coefficient~\eqref{eq:kappa},

\begin{equation}
\kappastar{F} \geq \frac{\lfloor \nworkers/2 \rfloor}{\lceil \nworkers/2 \rceil - \nbyz}.
\label{eq:minimax_lower}
\end{equation}

Consequently, by Theorem~\ref{thm:main}, majority vote is minimax optimal among binary aggregators. That is, $\min_{F \in \mathcal{F}_{\mathrm{bin}}} \kappastar{F} = \kappastar{\aggregator}$.
\end{theorem}

\begin{proof}
If the votes are split as evenly as possible, any output disagrees with about half of the workers.
We put all these workers in $\refset$, and complete $\refset$ with workers that agree with the output.
Then few workers of $\refset$ support the output, and the ratio in~\eqref{eq:kappa} is large.

\emph{Step 1: one coordinate is enough.}
Fix $F$ and choose a sign $v_i \in \{-1,+1\}$ for each worker $i$.
Consider the input in which worker $i$ sends $x_i = (v_i, +1, \dots, +1) \in \signspace$,
that is, they may only disagree in coordinate~1.
Since in coordinates $j \geq 2$ all workers agree, $V_j = 0$.
These coordinates add nothing to the denominator of~\eqref{eq:kappa}, and they add $N_j \geq 0$ to the numerator, so the ratio in~\eqref{eq:kappa} is at least $\rho_1$.
Lemma~\ref{lem:ratio} still applies when $\aggregator$ is replaced by $F$, because its proof only uses the value of the output.
So, if
$a_1$ workers of $\refset$ agree with $[F(\inputvectors)]_1$, with $1 \le a_1 \le \nworkers - \nbyz - 1$, then

\begin{equation}
\kappastar{F} \;\geq\; \rho_1 = \frac{\nworkers - \nbyz - a_1}{a_1}.
\end{equation}

The condition on $a_1$ guarantees $V_1 > 0$. {}
This ratio is large when $a_1$ is small, so we look for sets $\refset$ with few supporters of the output, but at least one.

\emph{Step 2: odd $\nworkers$.}
Let $\frac{\nworkers+1}{2}$ workers vote $-1$ and $\frac{\nworkers-1}{2}$ workers vote $+1$.
The aggregator must output either $-1$ or $+1$ in coordinate~1.

\begin{enumerate}[(i)]
\item \textbf{Case of output $-1$.} Let $\refset$ contain all $\frac{\nworkers-1}{2}$ workers voting $+1$, plus $\frac{\nworkers+1}{2} - \nbyz$ workers voting $-1$. Then $a_1 = \frac{\nworkers+1}{2} - \nbyz \geq 1$, and
\begin{equation}
\rho_1^- = \frac{\nworkers - 1}{\nworkers - 2\nbyz + 1}.
\end{equation}

\item \textbf{Case of output $+1$.} Let $\refset$ contain all $\frac{\nworkers+1}{2}$ workers voting $-1$, plus $a_1 = \frac{\nworkers-1}{2} - \nbyz$ workers voting $+1$. If $\nbyz < \frac{\nworkers-1}{2}$, then $a_1 \geq 1$, and
\begin{equation}
\rho_1^+ = \frac{\nworkers + 1}{\nworkers - 2\nbyz - 1}.
\end{equation}

This value $\rho_1^+$ is larger than $\rho_1^-$
, since its numerator is larger and its denominator is smaller.
If $\nbyz = \frac{\nworkers-1}{2}$,
we would have $a_1 = 0$ and $V_\refset=0$.
In this case,
let $\refset$ contain one worker voting $+1$ and $\frac{\nworkers-1}{2}$ workers voting $-1$. Then $\rho_1^+ = \frac{\nworkers-1}{2}$, which equals $\frac{\nworkers-1}{\nworkers-2\nbyz+1}$ for this value of $\nbyz$.
\end{enumerate}
We do not know which output $F$ returns, so using the smaller of both cases: $\kappastar{F} \geq \frac{\nworkers-1}{\nworkers-2\nbyz+1}$.

\emph{Step 3: even $\nworkers$.}
Let $\nworkers/2$ workers vote $-1$ and $\nworkers/2$ workers vote $+1$.
If the aggregator outputs $-1$, let $\refset$ contain all $\nworkers/2$ workers voting $+1$, plus $\nworkers/2 - \nbyz$ workers voting $-1$.
Then $a_1 = \nworkers/2 - \nbyz \geq 1$, and the ratio is $\frac{\nworkers/2}{\nworkers/2 - \nbyz} = \frac{\nworkers}{\nworkers-2\nbyz}$.
If it outputs $+1$, the symmetric construction gives the same ratio.

\emph{Step 4: optimality.}
By Theorem~\ref{thm:main}, majority vote reaches this lower bound.
\qed
\end{proof}

\subsection{Upper Bound for Unanimity-Preserving Rules}

Theorem~\ref{thm:binary_minimax} shows that no binary rule does better than majority vote.
We now look at the other side: how badly can a binary rule perform, if it respects agreement among workers?

\begin{proposition}
\label{prop:binary_ceiling}
Let $\nworkers \geq 2$ and $\nbyz < \nworkers/2$. Every unanimity-preserving rule $F \in \mathcal{F}_{\mathrm{bin}}$ satisfies
\begin{equation}
\label{eq:ceiling}
\kappastar{F} \le \nworkers - \nbyz - 1.
\end{equation}
\end{proposition}

\begin{proof}
Fix an input and a set $\refset \in \refsubsets$ with $\refvariance > 0$.
Consider first a coordinate $j$ in which all workers of $\refset$ agree.
Then $V_j = 0$.
Since $F$ preserves unanimity, its output is the common vote of $\refset$, so $N_j = 0$.
This coordinate contributes nothing to the ratio in~\eqref{eq:kappa}.

Consider a coordinate $j$ with $V_j > 0$.
At least one worker of $\refset$ agrees with the output, and at least one disagrees.
That is, the number $a_j$ of workers of $\refset$ that agree with the output satisfies $1 \le a_j \le \nworkers - \nbyz - 1$.
By Lemma~\ref{lem:ratio}, $\rho_j = \frac{\nworkers - \nbyz - a_j}{a_j}$.
This ratio is largest when $a_j = 1$, which gives
$\rho_j \le \nworkers - \nbyz - 1$.

Finally, as in the proof of Lemma~\ref{lem:lift}, the ratio in~\eqref{eq:kappa} is a weighted average of the ratios $\rho_j$ over the coordinates with $V_j > 0$.
It is therefore at most $\nworkers - \nbyz - 1$.
Since this holds for every input and every $\refset$, we obtain $\kappastar{F} \le \nworkers - \nbyz - 1$.
\qed
\end{proof}

\paragraph{The upper bound is attained.}
Consider the rule that returns, in each coordinate, the sign sent by at least $\nworkers-\nbyz$ workers when there is one, and the minority sign otherwise.
This rule is unanimity-preserving.

For $\nbyz < \nworkers/2 - 1$, let $\nbyz + 1$ workers vote $+1$ and $\nworkers - \nbyz - 1$ workers vote $-1$ in every coordinate.
No side reaches $\nworkers - \nbyz$ votes, and $+1$ is the minority sign.
Let $\refset$ contain one worker voting $+1$ and the $\nworkers - \nbyz - 1$ workers voting $-1$.
Then $a_j = 1$ in every coordinate, and~\eqref{eq:rho} gives the ratio $\nworkers - \nbyz - 1$.

At the last admissible value $\nbyz = \lceil \nworkers/2 \rceil - 1$, the same configuration behaves differently.
For odd $\nworkers$, the $+1$ side has exactly $\nworkers-\nbyz$ votes, so the rule returns $+1$, and the same choice of $\refset$ again gives ratio $\nworkers - \nbyz - 1$.
For even $\nworkers$, the two sides tie at $\nworkers/2$ votes, below the threshold $\nworkers-\nbyz = \nworkers/2+1$, so the rule above is not defined; majority vote attains the bound by Proposition~\ref{prop:hierarchy}.

\subsection{Hierarchy of Bounds}
\label{sec:hierarchy}

\begin{figure}[t]
  \centering
  \includegraphics[width=0.8\textwidth]{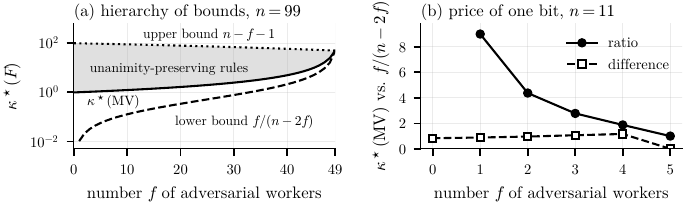}
  \caption{(a)~Hierarchy of bounds for $\nworkers=99$, on a log scale (lower bound shown for $\nbyz\geq 1$).
  The shaded region, between $\kappastar{\aggregator}$ and $\nworkers-\nbyz-1$,
  contains the coefficient of every unanimity-preserving binary rule.
  The curves meet at $\nbyz=49$.
  (b)~Price of one bit for $\nworkers=11$ (Section~\ref{sec:discussion}).
  The ratio $\kappastar{\aggregator}/\bigl(\nbyz/(\nworkers-2\nbyz)\bigr)$ falls from $9$ at $\nbyz=1$ to $1$ at $\nbyz=5$, while the difference
  stays close to $1$, until it drops to $0$ at $\nbyz=5$.}
  \label{fig:hierarchy}
\end{figure}

Figure~\ref{fig:hierarchy}(a) shows the three numbers introduced
in
this section for $\nworkers = 99$ workers.
The coefficient of majority vote stays below the upper bound, and the three numbers become equal when $\nbyz$ takes its largest admissible value.
The coefficient of every unanimity-preserving binary rule lies between the second and the third.
We call this ordering the \emph{hierarchy of bounds}, and we prove it in Proposition~\ref{prop:hierarchy}.

Let $q \triangleq \lceil \nworkers/2 \rceil - \nbyz$.
In the worst case of Theorem~\ref{thm:main}, $q$ is the number of workers of $\refset$ that agree with the output, while $\lfloor \nworkers/2 \rfloor$ workers of $\refset$ disagree with it.
By Theorem~\ref{thm:main}, the coefficient of majority vote is the ratio of these two numbers.
\begin{equation}
\kappastar{\aggregator} = \frac{\lfloor \nworkers/2 \rfloor}{q}.
\label{eq:kappa_q}
\end{equation}
Note that
$q = 1$ exactly when $\nbyz$ takes its largest admissible value, $\nbyz = \lceil \nworkers/2 \rceil - 1$.

\begin{proposition}
\label{prop:hierarchy}
Let $\nworkers \geq 2$ and $\nbyz < \nworkers/2$. For every unanimity-preserving $F \in \mathcal{F}_{\mathrm{bin}}$,
\begin{equation}
\frac{\nbyz}{\nworkers - 2\nbyz}
\;\le\; \kappastar{\aggregator}
\;\le\; \kappastar{F}
\;\le\; \nworkers - \nbyz - 1.
\label{eq:hierarchy}
\end{equation}
The first inequality is an equality if and only if $\nworkers$ is odd and $\nbyz = \frac{\nworkers-1}{2}$.
The coefficient of majority vote equals the upper bound if and only if $\nbyz = \lceil \nworkers/2 \rceil - 1$.
In that case, every unanimity-preserving rule has the same coefficient as majority vote.
\end{proposition}

\begin{proof}
The middle inequality is Theorem~\ref{thm:binary_minimax}, and the right one is Proposition~\ref{prop:binary_ceiling}.

\emph{Left inequality.}
For even $\nworkers$, $\kappastar{\aggregator} = \frac{\nworkers}{\nworkers-2\nbyz}$, which is larger than $\frac{\nbyz}{\nworkers-2\nbyz}$ since $\nbyz < \nworkers$.
For odd $\nworkers$, write $h = \frac{\nworkers-1}{2}$.
Then $\nbyz = h + 1 - q$ and $\nworkers - 2\nbyz = 2q - 1$, so
\begin{equation}
\kappastar{\aggregator} - \frac{\nbyz}{\nworkers - 2\nbyz}
= \frac{h}{q} - \frac{h + 1 - q}{2q - 1}
= \frac{(q-1)(h+q)}{q(2q-1)}.
\label{eq:gap_q}
\end{equation}
This difference is non-negative, and it is zero if and only if $q = 1$, that is, $\nbyz = \frac{\nworkers-1}{2}$.

\emph{Majority vote and the upper bound.}
Since $\nworkers - \nbyz - 1 = \lfloor \nworkers/2 \rfloor + q - 1$, we have
\begin{equation}
(\nworkers - \nbyz - 1) - \kappastar{\aggregator}
= (q - 1) + \lfloor \nworkers/2 \rfloor \left(1 - \frac{1}{q}\right)
= (q-1)\left(1 + \frac{\lfloor \nworkers/2 \rfloor}{q}\right).
\end{equation}
This difference is non-negative, and it is zero if and only if $q = 1$, that is, $\nbyz = \lceil \nworkers/2 \rceil - 1$.
In that case, $\kappastar{\aggregator} = \nworkers-\nbyz-1$ in~\eqref{eq:hierarchy}, so we must have $\kappastar{F} = \kappastar{\aggregator}$.
\qed
\end{proof}

Combining Proposition~\ref{prop:hierarchy} with Theorem~\ref{thm:binary_minimax}, the universal lower bound $\nbyz/(\nworkers-2\nbyz)$ holds for every binary rule on sign vectors.

\section{Convergence of SignSGD under Byzantine Faults}
\label{sec:convergence}

Section~\ref{sec:main} shows that majority vote has a finite robustness coefficient $\kappastar{\aggregator}$ for every $\nbyz < \nworkers/2$.
This coefficient compares the output with the mean $\refmean$ of the signs sent by candidate honest sets (Section~\ref{sec:model}), not with the true gradient.
In this section, we link the two and use the convergence analysis of~\cite{bernstein2018signsgd}
to show that SignSGD is Byzantine fault tolerant (Theorem~\ref{thm:convergence}).

\subsection{Sign Errors of Majority Vote}
\label{sec:error_term}

Fix a set $\refset \in \refsubsets$, a coordinate $j$ and a sign $s \in \{-1,+1\}$. Later $s$ will be the sign of the true gradient.
Let $\varepsilon_j \triangleq \frac{\bigl|\{ i \in \refset : x_{i,j} \neq s \}\bigr|}{\nworkers - \nbyz}$
denote the fraction of workers of $\refset$ that disagree with $s$ in coordinate $j$.

\begin{lemma}
\label{lem:sign_transfer}
For every input, every $\refset \in \refsubsets$, every coordinate $j$ and every sign $s \in \{-1, +1\}$,
\begin{equation}
\mathbb{I}\bigl[\aggregator_j \neq s\bigr] \le \bigl(\kappastar{\aggregator} + 1\bigr)\, \varepsilon_j.
\label{eq:sign_transfer}
\end{equation}
Equivalently, $\aggregator_j \neq s$ implies
\begin{equation}
\varepsilon_j \geq \frac{1}{\kappastar{\aggregator} + 1} = \frac{\lceil \nworkers/2 \rceil - \nbyz}{\nworkers - \nbyz},
\label{eq:threshold_fraction}
\end{equation}
and this threshold is attained.
\end{lemma}

\begin{proof}
If $\aggregator_j = s$, the left-hand side of~\eqref{eq:sign_transfer} is $0$.
Otherwise, $\aggregator_j = -s$.
We write the quantities of Section~\ref{sec:main} in terms of $\varepsilon_j$, and then apply the robustness bound in coordinate~$j$.

\emph{Step 1: mean, variance and distance in coordinate $j$.}
A fraction $\varepsilon_j$ votes $-s$, so a fraction $1 - \varepsilon_j$ of the workers of $\refset$ votes $s$.
With~\eqref{eq:var_coord} for $V_j$, and since the output is $-s$,
\begin{align*}
\refcoordmean{j} &= (1 - \varepsilon_j)\, s + \varepsilon_j\, (-s) = s\,(1 - 2\varepsilon_j),\\
V_j &= 1 - \refcoordmean{j}^2 = 1 - (1 - 2\varepsilon_j)^2 = 4\varepsilon_j(1 - \varepsilon_j),\\
N_j &= \bigl(-s - \refcoordmean{j}\bigr)^2 = \bigl(-2s\,(1 - \varepsilon_j)\bigr)^2 = 4(1 - \varepsilon_j)^2.
\end{align*}

\emph{Step 2: robustness bound in coordinate $j$.}
If $V_j > 0$, Lemmas~\ref{lem:ratio} and~\ref{lem:coord} give $\rho_j = N_j/V_j \le \kappastar{\aggregator}$.
If $V_j = 0$, the proof of Lemma~\ref{lem:lift} gives $N_j = 0$.
In both cases, $N_j \le \kappastar{\aggregator}\, V_j$, that is,
\[
4(1 - \varepsilon_j)^2 \le 4\kappastar{\aggregator}\, \varepsilon_j(1 - \varepsilon_j).
\]

\emph{Step 3: solving for $\varepsilon_j$.}
If $\varepsilon_j = 0$, then all workers of $\refset$ vote $s$. Since $|\refset| = \nworkers-\nbyz > \nworkers/2$, this is a strict majority, so $\aggregator_j = s$, which contradicts the case $\aggregator_j = -s$. Hence $\varepsilon_j > 0$.
If $\varepsilon_j = 1$, then~\eqref{eq:threshold_fraction} holds.
Otherwise, $1 - \varepsilon_j > 0$, and dividing by $4(1 - \varepsilon_j)$ gives $1 - \varepsilon_j \le \kappastar{\aggregator}\,\varepsilon_j$, that is, $\varepsilon_j \geq 1/(\kappastar{\aggregator} + 1)$.

\emph{Closed form and attainment.}
By~\eqref{eq:kappa_q}, $\kappastar{\aggregator} + 1 = (\lfloor \nworkers/2 \rfloor + q)/q = (\nworkers - \nbyz)/(\lceil \nworkers/2 \rceil - \nbyz)$, since $\lfloor \nworkers/2 \rfloor + \lceil \nworkers/2 \rceil = \nworkers$.
In the worst-case inputs of Lemma~\ref{lem:lift}, exactly $\lceil \nworkers/2 \rceil - \nbyz$ workers of $\refset$ agree with the output.
Taking $s$ opposite to the output makes~\eqref{eq:threshold_fraction} an equality.
\qed
\end{proof}

The right-hand side of~\eqref{eq:sign_transfer} has two parts.
The term $\varepsilon_j$ counts the errors of the workers of $\refset$ themselves.
The term $\kappastar{\aggregator}\,\varepsilon_j$ is the amplification caused by the other $\nbyz$ workers.
Their votes do not appear anywhere, so the bound holds whatever they send.
For example, for $\nworkers = 11$ and $\nbyz = 3$, majority vote can be wrong only if at least $3$ of the $8$ workers of $\refset$ are wrong.

\emph{Other binary rules.} {}
This proof uses the robustness coefficient only through the inequality $N_j \le \kappastar{\aggregator}\, V_j$ (Step~2), and this route extends to other rules. {}
Let $F$ be a binary rule that is coordinate-wise and unanimity-preserving (Definition~\ref{def:unanimity}).
If $V_j = 0$, unanimity gives $N_j = 0$.
Otherwise, take the input that agrees with the given one in coordinate~$j$, and in which all workers send $+1$ in every other coordinate.
Since $F$ is coordinate-wise, its output in coordinate~$j$ does not change, and since $F$ is unanimity-preserving, the other coordinates have $N = V = 0$.
The ratio in~\eqref{eq:kappa} is then $N_j/V_j$, so $N_j \le \kappastar{F}\, V_j$.
So Lemma~\ref{lem:sign_transfer} and Theorem~\ref{thm:convergence} extend to these rules, with $\kappastar{F}$ in place of $\kappastar{\aggregator}$, and by Theorem~\ref{thm:binary_minimax}, majority vote gives the smallest factor in this bound.

\subsection{From Sign Errors to Convergence}
\label{sec:rate}

\paragraph{Training with SignSGD.}
The workers minimize a differentiable loss $\loss \colon \vectorspace \to \mathbb{R}$, with gradient $\grad_t \triangleq \nabla\loss(\model_t)$ at round $t$.
The set $\honest$ of honest workers is fixed, with $|\honest| \geq \nworkers - \nbyz$, and each of them sends the sign of
a stochastic gradient $\tilde{\grad}_{i,t}$ computed on a mini-batch of size $b$.
The adversarial workers send arbitrary sign vectors, possibly after observing the honest messages, $\grad_t$ and all past rounds, and they may collude.
The server broadcasts the output of majority vote, and every worker updates the model $\model$ with step size $\eta > 0$:
\begin{equation}
\model_{t+1} = \model_t - \eta \, \aggregator(\inputvectors_t),
\qquad \text{where } \inputvectors_t = (x_{1,t}, \dots, x_{\nworkers,t}).
\label{eq:signsgd}
\end{equation}

\begin{assumption}
\label{ass:signsgd}
We use the assumptions of~\cite{bernstein2018signsgd}
\begin{enumerate}[(i)]
  \item \emph{Lower bound.} There is $\loss^\star$ such that $\loss(\model) \geq \loss^\star$ for all $\model \in \vectorspace$.
  \item \emph{Smoothness.} There is a vector $L \in \vectorspace$%
  with non-negative entries such that, for all $\model, y \in \vectorspace$,
  \begin{equation}
  \bigl|\loss(y) - \loss(\model) - \langle \nabla\loss(\model), y - \model \rangle\bigr| \le \frac{1}{2}\sum_{j=1}^{\dimension} L_j (y_j - \model_j)^2.
  \label{eq:smooth}
  \end{equation}
  \item \emph{Honest gradients.} Given the history up to round $t$, the stochastic gradient of every honest worker is unbiased, with variance at most $\sigma_j^2/b$ in coordinate $j$.
\end{enumerate}
\end{assumption}

Condition~(iii) means that all honest workers estimate the same gradient $\grad_t$; this is the homogeneous-data regime of~\cite{bernstein2018signsgd}.
We assume nothing on the shape of the noise, and the honest workers need not be independent.
This holds, for example, when each honest worker averages $b$ independent samples whose variance in coordinate $j$ is at most $\sigma_j^2$; independence is needed only within a mini-batch, not across workers.

\paragraph{Wrong signs are the only channel.}
\label{sec:one_step}
Since every coordinate of the update has size $\eta$, condition~(ii) gives,
for every input (Appendix~\ref{app:one_step}, following~\cite[Appendix~B]{bernstein2018signsgd}),

\begin{equation}
\loss(\model_{t+1}) - \loss(\model_t)
\le -\eta\,\norm{\grad_t}_1 + 2\eta\,\mathcal{E}_t + \frac{\eta^2}{2}\norm{L}_1,
\quad
\mathcal{E}_t \triangleq \sum_{j=1}^{\dimension} |\grad_{t,j}| \, \mathbb{I}\bigl[\aggregator_j(\inputvectors_t) \neq \operatorname{sign}(\grad_{t,j})\bigr].
\label{eq:one_step}
\end{equation}

When every sign is right, the loss decreases by $\eta$ times the $\ell_1$ norm of the gradient.
The last term is the cost of curvature, which is small when $\eta$ is small. The aggregation rule appears only in the error term $\mathcal{E}_t$, the gradient mass on which the output has the wrong sign. The whole effect of the adversaries on training goes through this error term. {}
Fix a set $\refset \subseteq \honest$ with $|\refset| = \nworkers - \nbyz$.
The lemma applies to every subset $\refset$ of size $\nworkers-\nbyz$, even when its complement contains honest workers; the workers outside $\refset$ are treated as arbitrary, which only makes the bound more pessimistic.
Let $\varepsilon_{t,j}$ be the fraction of workers of $\refset$ whose sign is wrong in coordinate $j$ at round $t$. Lemma~\ref{lem:sign_transfer} with $s = \operatorname{sign}(\grad_{t,j})$ gives,

\begin{equation}
\mathcal{E}_t \le \bigl(\kappastar{\aggregator} + 1\bigr) \sum_{j=1}^{\dimension} |\grad_{t,j}|\, \varepsilon_{t,j}.
\label{eq:error_bound}
\end{equation}

Any bound on how often honest workers send a wrong sign becomes a convergence guarantee, at the price of the factor $\kappastar{\aggregator} + 1$.
For example, if the honest workers compute exact gradients, they are never wrong, so $\mathcal{E}_t = 0$ for every $\nbyz < \nworkers/2$, and SignSGD makes the same progress as without adversaries.
With stochastic gradients, condition~(iii) and Markov's inequality bound the honest error rate on average (Appendix~\ref{app:expected_error}):

\begin{equation}
\mathbb{E}\bigl[\mathcal{E}_t \bigm| \model_0, \dots, \model_t\bigr] \le \bigl(\kappastar{\aggregator} + 1\bigr) \frac{\norm{\sigma}_1}{\sqrt{b}}.
\label{eq:expected_error}
\end{equation}

\begin{theorem}[Convergence under Byzantine faults]
\label{thm:convergence}
Let $\nworkers \geq 2$ and $\nbyz < \nworkers/2$, and let Assumption~\ref{ass:signsgd} hold.
Run~\eqref{eq:signsgd} for $T$ rounds, with step size $\eta = 1/\sqrt{\norm{L}_1 T}$ and batch size $b = T$.
Then, against any adversarial workers, omniscient and colluding,
\begin{equation}
\frac{1}{T} \sum_{t=0}^{T-1} \mathbb{E}\bigl[\norm{\grad_t}_1\bigr]
\le \frac{1}{\sqrt{T}} \Bigl[ \sqrt{\norm{L}_1} \Bigl( \loss(\model_0) - \loss^\star + \frac{1}{2} \Bigr) + 2\bigl(\kappastar{\aggregator} + 1\bigr) \norm{\sigma}_1 \Bigr].
\label{eq:convergence}
\end{equation}
\end{theorem}

\begin{proof}
Take expectations in~\eqref{eq:one_step}, use~\eqref{eq:expected_error} with $b = T$, and sum over the $T$ rounds; the loss telescopes.
Appendix~\ref{app:proof_convergence} gives the details.
\qed
\end{proof}

\subsection{Interpretation}
\label{sec:convergence_interpretation}

\paragraph{Rate.}
Each worker uses $bT = T^2$ stochastic gradients, so the rate is $N^{-1/4}$ in the number $N$ of stochastic gradients per worker, as for a single worker~\cite[Theorem~1]{bernstein2018signsgd}.
The adversarial workers only multiply the noise term by
$\kappastar{\aggregator} + 1 = \frac{\nworkers - \nbyz}{\lceil \nworkers/2 \rceil - \nbyz}.$
For $\nworkers = 11$, this factor equals $11/6 \approx 1.8$ at $\nbyz = 0$, $8/3 \approx 2.7$ at $\nbyz = 3$, and $6$ at $\nbyz = 5$.
For any fixed fraction $\nbyz/\nworkers<1/2$, it stays bounded as $\nworkers$ grows.

\paragraph{Comparison and limitations.}
Without adversarial workers, \cite[Theorem~2]{bernstein2018signsgd} gives a bound of the same form for majority vote over $\nworkers$ workers, with $\norm{\sigma}_1/\sqrt{\nworkers}$ in place of $(\kappastar{\aggregator} + 1)\norm{\sigma}_1$.
This variance reduction relies on two assumptions that we do not make: the workers are independent, and the gradient noise is unimodal and symmetric, which allows Gauss's inequality in place of Markov's.
Without independence, Lemma~\ref{lem:sign_transfer} cannot be improved, even in expectation.
For odd $\nworkers$, let a uniformly random group of $\frac{\nworkers+1}{2} - \nbyz$ honest workers be wrong with probability $\pi$, with the adversarial workers voting with them.
Each honest worker is then wrong with probability $\pi/(\kappastar{\aggregator} + 1)$, while majority vote is wrong with probability $\pi$.
So the factor $\kappastar{\aggregator} + 1$, which is at most $2$ at $\nbyz = 0$, is the price of allowing arbitrary correlations between honest workers.
Whether variance reduction survives adversarial workers is open (Section~\ref{sec:open}).
Finally, the guarantee requires homogeneous data and a batch size that grows with $T$, as in~\cite{bernstein2018signsgd}.
While $\kappastar{\aggregator}$ is exact, we do not claim that~\eqref{eq:convergence} is tight.
\section{Discussion and Conclusion}
\label{sec:discussion}

We discuss the implications of our results, the role of tie-breaking, and open problems.

\subsection{The Price of One-Bit Aggregation}
\label{sec:price}

Theorem~\ref{thm:main} shows that majority vote has a positive coefficient even without adversarial workers.
At $\nbyz = 0$, it equals $\frac{\nworkers-1}{\nworkers+1}$ for odd $\nworkers$, and $1$ for even $\nworkers$.
Note that the plain average has coefficient $0$ in this case, since it returns the exact mean of all inputs.
This gap is the cost of rounding the output to a sign vector. {}

The same comparison can be made for every $\nbyz$.
The universal lower bound $\frac{\nbyz}{\nworkers-2\nbyz}$ is the smallest coefficient that any rule over $\vectorspace$ could have, and at $\nbyz = 0$ the plain average attains it.
So the gap between $\kappastar{\aggregator}$ and this bound measures the price of binary pipeline: the rounding cost, plus
the effect of the adversarial workers on a binary pipeline.
Since we do not know whether a real-valued rule attains the universal lower bound when $\nbyz > 0$, the gap is an upper bound on this price.
For odd $\nworkers$, the gap is
\begin{equation}
\kappastar{\aggregator} - \frac{\nbyz}{\nworkers - 2\nbyz} = \frac{(\nworkers - \nbyz)(\nworkers - 2\nbyz - 1)}{(\nworkers - 2\nbyz + 1)(\nworkers - 2\nbyz)},
\label{eq:price_gap}
\end{equation}
which is~\eqref{eq:gap_q} written in terms of $\nworkers$ and $\nbyz$.
It is positive for $\nbyz < \frac{\nworkers-1}{2}$, and it is zero at $\nbyz = \frac{\nworkers-1}{2}$.
For even $\nworkers$, the gap is $\frac{\nworkers - \nbyz}{\nworkers - 2\nbyz}$, which is always positive.

Relative to the universal lower bound, one-bit aggregation costs the most when there are few adversarial workers. {}
For example, for odd $\nworkers$ and $\nbyz = 1$, majority vote has coefficient $1$, while the universal lower bound is $\frac{1}{\nworkers-2}$.
Their ratio is $\nworkers-2$.
As $\nbyz$ grows, this ratio decreases, and for odd $\nworkers$ it equals $1$ at the largest admissible value of $\nbyz$.
Note that the difference~\eqref{eq:price_gap} behaves differently.
For $\nworkers = 11$, it grows from $0.83$ at $\nbyz = 0$ to $1.17$ at $\nbyz = 4$, then drops to $0$ at $\nbyz = 5$ (Figure~\ref{fig:hierarchy}(b)).
For even $\nworkers$, it grows with $\nbyz$.

\subsection{The Cost of Tie-Breaking}
\label{sec:tie}
For even $\nworkers$, majority vote with $\operatorname{sign}(0)=1$ returns the same output as plain majority vote over $\nworkers+1$ voters, in which an extra voter always votes $+1$.
This extra voter belongs to no set $\refset$. {}
This is what the adversarial workers do in the even worst case (Section~\ref{sec:lift}).
So the extra voter behaves as one more adversarial worker.
This explains why the even case is the odd case with $(\nworkers+1, \nbyz+1)$ in place of $(\nworkers, \nbyz)$:

\[
\frac{(\nworkers+1)-1}{(\nworkers+1) - 2(\nbyz+1) + 1} = \frac{\nworkers}{\nworkers-2\nbyz}.
\]

By Theorem~\ref{thm:binary_minimax}, every deterministic binary rule has $\kappastar{F} \geq \frac{\nworkers}{\nworkers-2\nbyz}$ for even $\nworkers$, so any other deterministic way of breaking ties pays at least this price.
In terms of votes, the extra worker buys nothing in the worst case: by Lemma~\ref{lem:sign_transfer}, majority vote can be wrong in a coordinate only if
at least $\lceil \nworkers/2 \rceil - \nbyz$ honest workers are wrong there,
and this number is the same for $2m-1$ and $2m$ workers.
Excluding one worker when $\nworkers$ is even keeps this threshold, and it improves Theorem~\ref{thm:convergence}, whose factor $\kappastar{\aggregator}+1$ drops from $\frac{\nworkers-\nbyz}{\nworkers/2-\nbyz}$ to $\frac{\nworkers-1-\nbyz}{\nworkers/2-\nbyz}$, since that bound does not benefit from more honest workers.
This does not contradict Theorem~\ref{thm:binary_minimax}: excluding a worker is itself a deterministic binary rule on $\nworkers$ inputs, whose coefficient, measured against honest sets of size $\nworkers-\nbyz$, is still at least $\frac{\nworkers}{\nworkers-2\nbyz}$; the smaller value $\frac{\nworkers-2}{\nworkers-2\nbyz}$ is measured against honest sets of size $\nworkers-1-\nbyz$.
So, when honest workers may be correlated, an odd number of workers is preferable. With independent honest workers, more workers reduce the variance~\cite{bernstein2018signsgd}, and an extra worker may pay off.
Figure~\ref{fig:parity}(b) shows the coefficients for $\nbyz = 3$.

\subsection{Open Problems}
\label{sec:open}

Several directions remain open.
\begin{enumerate}[(i)]
    \item \textbf{Multi-level quantization.} For inputs in $\{-1, 0, +1\}$ or a larger finite alphabet, the counting argument should generalize, but the combinatorics become richer. The same holds for the output. For example, a server that outputs $0$ on a tie is no longer binary, so Theorem~\ref{thm:binary_minimax} does not apply to it. The optimal quantizer for a given robustness budget is unknown.
    \item \textbf{Randomized tie-breaking.} The robustness coefficient is defined for deterministic rules. Whether randomized tie-breaking can avoid the cost of Section~\ref{sec:tie}, for a suitable notion of expected coefficient, is unknown.

     \item \textbf{Sharper convergence guarantees.} Theorem~\ref{thm:convergence} assumes homogeneous data and a batch size growing with $T$. With independent honest workers, a concentration bound could replace Lemma~\ref{lem:sign_transfer} and recover the variance reduction of~\cite{bernstein2018signsgd} under adversarial workers. With heterogeneous data, honest workers estimate different gradients, and Assumption~\ref{ass:signsgd}(iii) fails. Comparing these guarantees to the rates of~\cite{mengoli2025signsgd} would clarify whether their bounds are tight.

    \item \textbf{Partial participation.} If only a random subset of workers participates in each round, the worst-case counting changes. The coefficient $\kappastar{F}$ likely increases, but the exact dependence on the participation rate is unknown.

    \item \textbf{Compression, adversaries and asynchrony.} To the best of our knowledge, known solutions combining fault tolerance and compression in distributed learning are synchronous. It is well known that, unlike the cornerstone problem in distributed computing that is consensus~\cite{fischer1985impossibility}, Byzantine machine learning \emph{can} be asynchronous~\cite{elmhamdi2021jungle}. The extent to which ML can sustain asynchrony and compression remains an interesting open problem that is beyond the scope of our work, which lays the foundations in the synchronous regime.
\end{enumerate}

\subsection{Conclusion}

In this work, we compute the exact robustness coefficient of majority vote over sign vectors, the aggregation rule of SignSGD, against omniscient and colluding adversaries.
We prove that majority vote is minimax optimal among binary aggregators, that is, no binary rule has a smaller coefficient.
We also establish a hierarchy of bounds connecting the universal lower bound for real-valued rules, the exact binary coefficient, and an upper bound for unanimity-preserving binary rules.
Both ends of this hierarchy are attained.
For odd $\nworkers$, all these bounds coincide when $\nbyz$ takes its largest admissible value.
We show that, for even $\nworkers$, deterministic tie-breaking costs exactly one adversarial worker, so an odd number of workers is preferable.

Without colluding adversarial workers, SignSGD is known to converge~\cite{bernstein2018signsgd, bernstein2019signsgd}. In the presence of colluding adversaries, the robustness of SignSGD was established only when assuming that the attackers would follow an optimal policy~\cite{akoun2022signsgdfaulttoleranceblindbyzantine, mengoli2025signsgd}. {}
Our results finally show that SignSGD is Byzantine fault tolerant under the strict definitions of distributed computing~\cite{lamport1982byzantine, lynch1996distributed}, at the price of the factor $\kappastar{\aggregator} + 1$ on the noise term, and that, once messages are reduced to one bit, no deterministic aggregation is more robust than majority vote.

\section*{AI Disclosure}
The authors developed the main ideas for all results without assistance from
large language models (LLMs). \textbf{Gemini} was used to verify handwritten derivations, transcribe photos of pen-and-paper notes into \LaTeX{}, and assist in drafting the link between our coordinate-wise robustness bounds and the SignSGD convergence analysis of~\cite{bernstein2018signsgd} (Appendix~\ref{app:convergence}). \textbf{Claude} was used to review the manuscript for consistency and clarity, to suggest cuts, and to draft and revise passages in an iterative way. Our original proof of Theorem~\ref{thm:main} treated the three cases in~\eqref{eq:threshold} separately; Claude suggested introducing the variables $a_j$ and $\tau_j$ to unify them, which shortened the proof of Lemma~\ref{lem:coord}. \textbf{DeepSeek} suggested the "partial participation" direction in Section \ref{sec:discussion}. All definitions, results, and proofs were independently verified by the authors, who take full responsibility for the integrity and originality of this submission.

\printbibliography

@article{akoun2022signsgdfaulttoleranceblindbyzantine,
      title={SignSGD: Fault-Tolerance to Blind and Byzantine Adversaries}, 
      author={Jason Akoun and Sebastien Meyer},
      journal = {arXiv preprint arXiv:2202.02085},
      year={2022},
      eprint={2202.02085},
      archivePrefix={arXiv},
      primaryClass={cs.LG},
      url={https://arxiv.org/abs/2202.02085}, 
}

@inproceedings{allouah2023fixing,
  title     = {Fixing by mixing: A recipe for optimal {Byzantine} {ML} under heterogeneity},
  author    = {Allouah, Youssef and Farhadkhani, Sadegh and Guerraoui, Rachid and Gupta, Nirupam and Pinot, Rafa{\"e}l and Stephan, John},
  booktitle = {International Conference on Artificial Intelligence and Statistics (AISTATS)},
  pages     = {1232--1300},
  year      = {2023},
  publisher = {PMLR}
}

@inproceedings{bareilles2026optimal,
  author    = {Bareilles, Gilles and Bouaziz, Wassim and Fageot, Julien and El-Mhamdi, El-Mahdi},
  title     = {Brief Announcement: Byzantine Machine Learning, {MultiKrum} and an Optimal Notion of Robustness},
  booktitle = {Proceedings of the ACM Symposium on Principles of Distributed Computing (PODC)},
  year      = {2026},
  pages     = {220--223},
  doi       = {10.1145/3796701.3815914},
  note      = {Full version available at \url{https://arxiv.org/abs/2602.03899}}
}

@inproceedings{bernstein2018signsgd,
  title     = {{signSGD}: Compressed optimisation for non-convex problems},
  author    = {Bernstein, Jeremy and Wang, Yu-Xiang and Azizzadenesheli, Kamyar and Anandkumar, Animashree},
  booktitle = {International Conference on Machine Learning (ICML)},
  pages     = {560--569},
  year      = {2018},
  publisher = {PMLR}
}

@inproceedings{bernstein2019signsgd,
  author    = {Jeremy Bernstein and Jiawei Zhao and Kamyar Azizzadenesheli and Anima Anandkumar},
  title     = {{signSGD} with Majority Vote is Communication Efficient And Fault Tolerant},
  booktitle = {International Conference on Learning Representations (ICLR)},
  year      = {2019},
  url       = {https://arxiv.org/abs/1810.05291},
}

@inproceedings{blanchard2017machine,
  author    = {Peva Blanchard and El-Mahdi El-Mhamdi and Rachid Guerraoui and Julien Stainer},
  title     = {Machine Learning with Adversaries: Byzantine Tolerant Gradient Descent},
  booktitle = {Advances in Neural Information Processing Systems 30 (NIPS)},
  year      = {2017},
  volume    = {30},
  url       = {https://arxiv.org/abs/1703.02757},
}

@article{bouhata2025byzantine,
  title={Byzantine fault tolerance in distributed machine learning: a survey},
  author={Bouhata, Djamila and Moumen, Hamouma and Mazari, Jocelyn Ahmed and Bounceur, Ahcene},
  journal={Journal of Experimental \& Theoretical Artificial Intelligence},
  volume={37},
  number={8},
  pages={1331--1389},
  year={2025},
  publisher={Taylor \& Francis}
}

@phdthesis{el2020robust,
  title={Robust distributed learning},
  author={El-Mhamdi, El-Mahdi},
  year={2020},
  school={EPFL}
}

@inproceedings{elmhamdi2018hidden,
  author    = {El-Mahdi El-Mhamdi and Rachid Guerraoui and S{\'e}bastien Rouault},
  title     = {The Hidden Vulnerability of Distributed Learning in Byzantium},
  booktitle = {Proceedings of the 35th International Conference on Machine Learning (ICML)},
  year      = {2018},
  volume    = {80},
  pages     = {3521--3530},
  publisher = {PMLR},
  url       = {https://arxiv.org/abs/1802.07927},
}

@inproceedings{elmhamdi2021jungle,
  author    = {El-Mahdi El-Mhamdi and Sadegh Farhadkhani and Rachid Guerraoui
               and Alexandre Guirguis and L{\^e} Nguy{\^e}n Hoang and S{\'e}bastien Rouault},
  title     = {Collaborative Learning in the Jungle (Decentralized, Byzantine, Heterogeneous, Asynchronous and Nonconvex Learning)},
  booktitle = {Advances in Neural Information Processing Systems 34 (NeurIPS)},
  year      = {2021},
  volume    = {34},
  pages     = {25044--25057},
  url       = {https://proceedings.neurips.cc/paper/2021/hash/d2cd33e9c0236a8c2d8bd3fa91ad3acf-Abstract.html},
}

@article{fischer1985impossibility,
  title={Impossibility of distributed consensus with one faulty process},
  author={Fischer, Michael J and Lynch, Nancy A and Paterson, Michael S},
  journal={Journal of the ACM (JACM)},
  volume={32},
  number={2},
  pages={374--382},
  year={1985},
  publisher={ACM, New York, NY, USA}
}

@phdthesis{gaucher2026,
  title={Contributions on Robust Distributed
Learning},
  author={Gaucher, Renaud},
  year={2026},
  school={Institut Polytechnique de Paris}
}

@article{jin2024sign,
  author={Jin, Richeng and Liu, Yuding and Huang, Yufan and He, Xiaofan and Wu, Tianfu and Dai, Huaiyu},
  journal={IEEE Transactions on Neural Networks and Learning Systems}, 
  title={Sign-Based Gradient Descent With Heterogeneous Data: Convergence and Byzantine Resilience}, 
  year={2025},
  volume={36},
  number={2},
  pages={3834-3846},
  doi={10.1109/TNNLS.2023.3345367}
}

@article{lamport1982byzantine,
  author  = {Leslie Lamport and Robert Shostak and Marshall Pease},
  title   = {The Byzantine Generals Problem},
  journal = {ACM Transactions on Programming Languages and Systems},
  year    = {1982},
  volume  = {4},
  number  = {3},
  pages   = {382--401},
}

@article{li2014communication,
  title={Communication efficient distributed machine learning with the parameter server},
  author={Li, Mu and Andersen, David G and Smola, Alexander and Yu, Kai},
  journal={Advances in neural information processing systems},
  volume={27},
  year={2014}
}

@book{lynch1996distributed,
  title={Distributed algorithms},
  author={Lynch, Nancy A},
  year={1996},
  publisher={Elsevier}
}

@article{mengoli2025signsgd,
  title   = {On the Byzantine Fault Tolerance of {signSGD} with Majority Vote},
  author  = {Mengoli, Emanuele and Moll, Luzius and Strozzi, Virgilio and El-Mhamdi, El-Mahdi},
  journal = {arXiv preprint arXiv:2502.19170},
  year    = {2025}
}

@phdthesis{rouault2022practical,
  title={Practical Byzantine-resilient Stochastic Gradient Descent},
  author={Rouault, S{\'e}bastien Louis Alexandre},
  year={2022},
  school={EPFL}
}

@article{rousseeuw1985multivariate,
  title={Multivariate estimation with high breakdown point},
  author={Rousseeuw, Peter J},
  journal={Mathematical Statistics and Applications Vol. B},
  volume={8},
  pages={283-297},
  year={1985},
  isbn = {978-94-010-8901-2},
  doi = {10.1007/978-94-009-5438-0_20}
}

@inproceedings{yin2018byzantine,
  author    = {Dong Yin and Yudong Chen and Kannan Ramchandran and Peter Bartlett},
  title     = {Byzantine-Robust Distributed Learning: Towards Optimal Statistical Rates},
  booktitle = {Proceedings of the 35th International Conference on Machine Learning (ICML)},
  year      = {2018},
  volume    = {80},
  pages     = {5650--5659},
  publisher = {PMLR},
  url       = {https://arxiv.org/abs/1803.01498},
}

\clearpage
\appendix
\section{Proofs for Section~\ref{sec:convergence}}
\label{app:convergence}

This appendix gives the probabilistic part of Section~\ref{sec:convergence}, following~\cite[Appendix~B]{bernstein2018signsgd}.
Throughout, $\mathbb{E}_t[\cdot] \triangleq \mathbb{E}[\cdot \mid \model_0, \dots, \model_t]$ denotes the expectation given the history up to round~$t$, and $\mathbb{P}_t$ the corresponding probability.
Given this history, the model $\model_t$ and its gradient $\grad_t$ are fixed, and only the mini-batches of round~$t$ are random.

\subsection{One Step of SignSGD}
\label{app:one_step}

We prove~\eqref{eq:one_step}.
The update~\eqref{eq:signsgd} is $\model_{t+1} - \model_t = -\eta\, \aggregator(\inputvectors_t)$, whose coordinates all have size $\eta$.
Condition~(ii) of Assumption~\ref{ass:signsgd}, with $\model = \model_t$ and $y = \model_{t+1}$, gives
\[
\loss(\model_{t+1}) - \loss(\model_t)
\le -\eta \sum_{j=1}^{\dimension} \grad_{t,j}\, \aggregator_j(\inputvectors_t) + \frac{\eta^2}{2} \norm{L}_1.
\]
In each coordinate, the product $\grad_{t,j}\, \aggregator_j(\inputvectors_t)$ equals $|\grad_{t,j}|$ when the output has the sign of the gradient, and $-|\grad_{t,j}|$ otherwise.
That is,
\[
\grad_{t,j}\, \aggregator_j(\inputvectors_t) = |\grad_{t,j}| - 2\,|\grad_{t,j}|\, \mathbb{I}\bigl[\aggregator_j(\inputvectors_t) \neq \operatorname{sign}(\grad_{t,j})\bigr].
\]
This also holds when $\grad_{t,j} = 0$, since both sides are then $0$.
Summing over $j$ gives $-\eta\,\norm{\grad_t}_1 + 2\eta\,\mathcal{E}_t$ for the first term, which proves~\eqref{eq:one_step}.
No property of the aggregation rule is used: \eqref{eq:one_step} holds for every input.

\subsection{Expected Error Term}
\label{app:expected_error}

We prove~\eqref{eq:expected_error}.
The bound~\eqref{eq:error_bound} holds for every input, but its right-hand side depends on the fractions $\varepsilon_{t,j}$, which depend on the mini-batches.
An honest worker can send a wrong sign because its stochastic gradient is noisy, so no worst-case bound on $\varepsilon_{t,j}$ is possible.
The only control on honest workers is condition~(iii), which is a statement about their mean and variance.
So we bound $\varepsilon_{t,j}$ on average, using two classical inequalities.
\begin{itemize}
  \item \emph{Markov's inequality.} For a random variable $Z \geq 0$ and $a > 0$, $\mathbb{P}[Z \geq a] \le \mathbb{E}[Z]/a$. Indeed, $a\, \mathbb{I}[Z \geq a] \le Z$, and we take expectations.
  \item \emph{Jensen's inequality} for the concave function $u \mapsto \sqrt{u}$. For every random variable $Y$, $\mathbb{E}|Y| = \mathbb{E}\sqrt{Y^2} \le \sqrt{\mathbb{E}[Y^2]}$.
\end{itemize}

\emph{One worker, one coordinate.}
Fix an honest worker $i$ and a coordinate $j$, and write $g = \grad_{t,j}$ and $\tilde g = \tilde{\grad}_{i,t,j}$.
If $g = 0$, the bound below is trivial, so assume $g \neq 0$.
If the sign of $\tilde g$ differs from the sign of $g$, then $\tilde g$ lies on the other side of $0$, or at $0$, so $|\tilde g - g| \geq |g|$.
Markov's inequality with $Z = |\tilde g - g|$ and $a = |g|$, then Jensen's inequality and condition~(iii), give
\[
\mathbb{P}_t\bigl[\operatorname{sign}(\tilde g) \neq \operatorname{sign}(g)\bigr]
\le \mathbb{P}_t\bigl[|\tilde g - g| \geq |g|\bigr]
\le \frac{\mathbb{E}_t|\tilde g - g|}{|g|}
\le \frac{\sqrt{\mathbb{E}_t[(\tilde g - g)^2]}}{|g|}
\le \frac{\sigma_j}{\sqrt{b}\, |g|}.
\]
The last step uses that $\tilde g$ is unbiased, so $\mathbb{E}_t[(\tilde g - g)^2]$ is its variance.
Multiplying by $|g|$ gives $|\grad_{t,j}|\, \mathbb{P}_t[x_{i,t,j} \neq \operatorname{sign}(\grad_{t,j})] \le \sigma_j/\sqrt{b}$.

\emph{Averaging over $\refset$.}
The fraction $\varepsilon_{t,j}$ is the average over $i \in \refset$ of the indicators $\mathbb{I}[x_{i,t,j} \neq \operatorname{sign}(\grad_{t,j})]$.
By linearity of expectation, $\mathbb{E}_t[\varepsilon_{t,j}]$ is the average of the corresponding probabilities.
This step needs no independence between honest workers.
Since $\refset \subseteq \honest$ is fixed and $\grad_t$ is fixed given the history, taking $\mathbb{E}_t$ in~\eqref{eq:error_bound} gives
\[
\mathbb{E}_t[\mathcal{E}_t]
\le \bigl(\kappastar{\aggregator} + 1\bigr) \sum_{j=1}^{\dimension} |\grad_{t,j}|\, \mathbb{E}_t[\varepsilon_{t,j}]
\le \bigl(\kappastar{\aggregator} + 1\bigr) \sum_{j=1}^{\dimension} \frac{\sigma_j}{\sqrt{b}}
= \bigl(\kappastar{\aggregator} + 1\bigr) \frac{\norm{\sigma}_1}{\sqrt{b}},
\]
which is~\eqref{eq:expected_error}.

\subsection{Proof of Theorem~\ref{thm:convergence}}
\label{app:proof_convergence}

Take $\mathbb{E}_t$ in~\eqref{eq:one_step}, and use~\eqref{eq:expected_error} with $b = T$:
\[
\mathbb{E}_t\bigl[\loss(\model_{t+1})\bigr] - \loss(\model_t)
\le -\eta\,\norm{\grad_t}_1 + 2\eta\bigl(\kappastar{\aggregator} + 1\bigr)\frac{\norm{\sigma}_1}{\sqrt{T}} + \frac{\eta^2}{2}\norm{L}_1.
\]
Take the full expectation, which removes the conditioning since $\mathbb{E}[\mathbb{E}_t[\cdot]] = \mathbb{E}[\cdot]$, and sum over $t = 0, \dots, T-1$.
The left-hand side telescopes to $\mathbb{E}[\loss(\model_T)] - \loss(\model_0)$, which is at least $\loss^\star - \loss(\model_0)$ by condition~(i).
Dividing by $\eta T$ and rearranging gives
\[
\frac{1}{T} \sum_{t=0}^{T-1} \mathbb{E}\bigl[\norm{\grad_t}_1\bigr]
\le \frac{\loss(\model_0) - \loss^\star}{\eta T} + 2\bigl(\kappastar{\aggregator} + 1\bigr)\frac{\norm{\sigma}_1}{\sqrt{T}} + \frac{\eta}{2}\norm{L}_1.
\]
With $\eta = 1/\sqrt{\norm{L}_1 T}$, the first and last terms equal $\sqrt{\norm{L}_1}\,(\loss(\model_0) - \loss^\star)/\sqrt{T}$ and $\sqrt{\norm{L}_1}/(2\sqrt{T})$, which gives~\eqref{eq:convergence}.
\qed

\end{document}